\documentclass[aps,pra,twocolumn,superscriptaddress,nofootinbib]{revtex4-2}

\usepackage{amsmath,amssymb,amsthm}
\usepackage{bm}
\usepackage{graphicx}
\graphicspath{{Plots/}}   % figures live in Plots/
\usepackage{xcolor}
\usepackage[colorlinks=true,allcolors=blue]{hyperref}

\newtheorem{proposition}{Proposition}
\newtheorem{assumption}{Assumption}
\theoremstyle{remark}

\newcommand{\E}{\mathbb{E}}
\newcommand{\Prob}{\mathbb{P}}
\newcommand{\Dset}{\mathcal{D}}
\newcommand{\cw}{c_w}                 % (4^w-1)/4^w
\newcommand{\smin}{s_{\min}}
\newcommand{\rOm}{r_{\Omega}}
\newcommand{\Hexp}{\mathsf{H}_{\exp}}

\begin{document}

\title{Certified mirror randomized benchmarking without assuming exponential decay}

\author{Nicolo Colombo}
\affiliation{Royal Holloway, University of London}

\date{\today}

\begin{abstract}
Mirror randomized benchmarking (MRB) underlies several error metrics that hardware developers report, such as layer error rates, layer fidelities and errors per layered gate. 
Computing their uncertainty requires assuming the process polarization decays exponentially with the circuit depth.
The assumption rarely holds in real-world hardware.
We compute error bars that are valid without it and for a finite number of circuits. 
The distribution of the random circuits is also arbitrary and can be fixed in advance. We only require that the circuits are sampled independently: the device may drift during a run, and the guarantees then hold for its performance averaged over the run.

Focusing on MRB, we obtain our certified confidence intervals for the process polarization using a recent testing-by-betting statistical approach. 
The intervals hold simultaneously for every depth range. 
To compare with standard RB all-depth average error rates, we use the certified intervals to design a test of the exponential decay assumption. 
When the test rejects the assumption, we quantify the departure from an exponential decay within the certified intervals for all depths. 
We prove our claims theoretically and test them against traditional approaches, such as $\chi^2$ and bootstrap, on simulations matched to, and runs on, Rigetti and IBM superconducting processors. 
Remarkably, we rejected the exponential-decay hypothesis in all our hardware runs, showing the practical need for assumption-free certification. 
\end{abstract}

\maketitle

% =====================================================================
\section{Introduction}
\label{sec:intro}
% =====================================================================

Randomized benchmarking (RB)~\cite{Emerson2005,  Knill2008, Magesan2011, Magesan2012} turned the decay of random-circuit performance with depth into averaged error rates, which hardware developers use to summarize, compare and monitor quantum processors. 
Since errors on isolated gates ignore crosstalk and idling errors, which appear only when gates run in parallel, attention has moved to metrics defined on whole \emph{layers} of parallel gates. 
Mirror RB (MRB)~\cite{Proctor2022MRB, Hines2023MRBUniversal} can measure layer-based metrics for channels with many qubits and including universal gate sets.
Different types of errors are reported. 
The Error Per Layer (EPL) is the average error rate $\rOm$ of a $w$-qubit layer drawn from a predefined distribution $\Omega$, mapped over qubit subsets to quantify crosstalk~\cite{Proctor2022MRB, Hines2023MRBUniversal, Tong2024GADD}.
The related EPL per qubit, defined as $1-(1-\rOm)^{1/w}$, and its approximation $\rOm/w$, are reported in IQM's benchmarks of processors~\cite{IQM2024Garnet, Hashim2024Tutorial};
IBM introduced layer process fidelity and the Error Per Layered Gate (EPLG) for direct RB in \cite{McKay2023LayerFidelity}.
EPLG can also be measured in MRB by embedding the same layers in mirror circuits, with good agreement~\cite[App.~A]{McKay2023LayerFidelity}.
Average layer fidelities and infidelities follow directly from the decay using standard depolarizing conversion~\cite{EPCL2026}.
Mean circuit polarizations, which do not require the exponential fit, also follow directly from mirror-circuit fidelity estimation and volumetric benchmarks~\cite{Proctor2022MCFE, Proctor2022Capabilities, QuantinuumBenchmarks}.

All of these except the last rely on fitting a decay rate to the data.
Errors around that fit~\cite{WallmanFlammia2014, Helsen2019FewSamples, Harper2019Statistical, Hincks2018Bayesian} hence rest on two assumptions: i) the exponential model is justified, that is, mean performance decays exponentially with depth and ii) the finite-sample estimation obtained from the available sampled circuits is a good representative of the population average variation. 
The first assumption holds for Markovian, time-independent noise~\cite{Proctor2017WhatRB, Wallman2018GateDependent, CarignanDugas2018, Proctor2022MRB} but can fail with drift, memory or context-dependent errors~\cite{Rudinger2019Context, Kwiatkowski2023}.
Minor violations include gate-dependent noise, leakage, and non-Markovian noise, which add depth-dependent corrections to the exponential decay  in \eqref{eq:expmodel} \cite{Wallman2018GateDependent, WoodGambetta2018, ChasseurWilhelm2015, FigueroaRomero2021, Brillant2025}. 
The second assumption is statistical and may not hold when a small fraction of circuits performs much worse than the rest because of rare defects or especially fragile layers.
Small samples, which often exclude them, may underestimate the uncertainty and fail to represent the true population error. 
Likelihood-ratio and $\chi^2$ tests of the decay model~\cite{Gaebler2012, Kwiatkowski2023}, context-dependence tests~\cite{Rudinger2019Context} and wildcard error~\cite{BlumeKohout2020Wildcard} check the first assumption but implicitly rely on the second.
Addressing the finite-sample uncertainty with a two-stage procedure, for example, by selecting good samples a posteriori, compromises the statistical validity of the reported errors and can be unreliable \cite{LeebPotscher2005}.

\paragraph*{Contribution.} Without introducing new metrics or proposing new decay models, this work quantifies the uncertainty of existing estimation strategies. 
The provided confidence intervals are statistically valid (i) when the exponential decay does not hold and (ii) for the number of circuits actually run.
The only required assumptions are that circuits are drawn independently, as in standard RB protocols, and that the device does not adapt to earlier circuit outcomes. 
If the device drifts during a run, the intervals hold for the mean polarization after averaging over the run (Sec.~\ref{sec:betting}). 
The starting point is a certified interval for the mean circuit polarization at each depth. 
These intervals naturally define certified average error rates per layer across every depth window at once (Proposition~\ref{prop:window}).
A device with non-exponential decay still gets certified error rates, which can be plotted, held against a threshold, printed on a specification sheet, used to choose device settings, and analyzed to extract physical insights about the underlying device.
The minimal hardware or circuit distribution assumptions make the certified window-specific intervals comparable across devices.

The certified error per layer varies across depth windows, showing where the decay is not exponential.  
Standard device-wise average rates are reliable only when the exponential-decay assumption holds at all depths, which we certify using a statistical test based on the polarization uncertainties built from the same data. 
If the test rejects the exponential-decay hypothesis, meaning some of the underlying MRB assumptions do not hold, we bound how large the departure from the best single-exponential fit is. 
We also provide a second test for refined decay models, such as leakage, gate dependence, or memory models.
When the decay is not exponential, the fitted error rates, and the $\chi^2$ or bootstrap error bars around them, have no physical meaning.

When the MRB model is correct, $\chi^2$ tests and bootstrap also provide sound uncertainty quantification. 
Assumption-supported confidence intervals are often sharper than distribution-free intervals.
This is expected, as distributional assumptions add information to the estimates. 
Finite-sample guarantees must allow for poor circuits that the data may not contain: an $\varepsilon$-rare failure is typically unseen among fewer than about $1/\varepsilon$ circuits. 
This argument is supported by a theoretical mean-polarization lower bound that depends on the number of circuits, and by synthetic rare-circuit simulations, where Gaussian intervals lose their coverage in the small-sample regime (App.~\ref{app:design}). 
Our simulations reproduce the hardware designs, with thousands of circuits per depth and $30$ shots each. 
The certified intervals are $3$--$5.4$ times wider than the Gaussian ones when the exponential-decay assumptions hold.
To reduce the certified interval widths at a fixed shot budget, practitioners should choose a design with many circuits per depth and fewer shots per circuit, as in~\cite{Kwiatkowski2023}. 
On our hardware data, spreading a fixed number of shots over more circuits narrows the certified intervals by up to a third (Sec.~\ref{sec:res-budget}).

Technically, we obtain assumption-free bounds on the mean polarization at each depth using a testing-by-betting approach~\cite{WaudbySmithRamdas2024, VovkWang2021}, in which a gambler bets against a hypothesis and is unlikely to grow rich unless it is false.
Ratios of the bounded polarizations give the window-specific error rates. 
The exponential decay is tested by comparing depths in pairs, which removes the unknown
state-preparation-and-measurement amplitude.
A second testing-by-betting procedure produces a p-value for the null hypothesis that the average process polarizations decay exponentially, $F(d) = A p^d$.  
We also define a test for general models with linear amplitudes. 
In that case, we solve a linear feasibility to find the best rates that pass through all certified intervals. 

\paragraph*{Results.} We ran the same designs on Rigetti's Cepheus-1-108Q and IBM's Kingston, at $3$ and $7$ qubits, and at $51$ qubits on Kingston (Sec.~\ref{sec:res-hw}). 
We report the certified window rates for each run; they hold under drift, for the decay averaged over the run (Sec.~\ref{sec:res-drift}). 
On both devices, the first layers carry about twice the error per layer of later depths.
At large depths, the error per layer approximates the Markovian prediction from each provider's calibration, which the first layers exceed. 
Consequently, our test rejects exponential decay in all cases, meaning that no single fitted rate describes these devices. 
Simulations based on the same designs confirm that the test never rejects the null hypothesis when we do not inject assumption violations. 
Simulations with injected memory, heating, leakage, or an early transient show that the Gaussian $95\%$ intervals for the EPLG missed the true average decay across all depths in every experiment in $13$ of the $20$ cases.
On hardware, a Gaussian fit to $3000$ circuits per depth on Cepheus at $w=3$ returned $1.58\%\pm0.01\%$, outside the certified range $[1.38,1.49]\%$ of the average decay over the same
depths.
The certified error per layer fell by about a factor of two between the early and later depth windows.
An additional finite-sample simulation shows how the Gaussian analysis fails when a few circuits fail (App.~\ref{app:design}).
Finally, we show how to mitigate hardware drift effects using an interleaving submission design, where different depths are sent in the same batch (Sec.~\ref{sec:res-drift}). 

The hardware and simulated datasets, and the code we used for the analysis, are available at \cite{MRBZenodo}.

% =====================================================================
\section{Methods}
\label{sec:methods}
% =====================================================================

\subsection{Mirror randomized benchmarking}
\label{sec:mrb}

Let $\Dset \subset \{2i: i \in \mathbb N \}$ be a set of predefined benchmark depths. 
An MRB experiment~\cite{Proctor2022MRB, Hines2023MRBUniversal} samples $N_d$ randomized mirror circuits,
\begin{equation}
  C=F_0^{-1}P_d\,L_1^{-1}\cdots P_{d/2+1}\,L_{d/2}^{-1}\,P_{d/2}\,L_{d/2}\cdots P_1\,L_1\,P_0\,F_0,
  \label{eq:circuit}
\end{equation}
where $F_0$ is an initial layer of uniformly random single-qubit Clifford gates ~\cite{Proctor2022MRB}, $d \in \Dset$, $L_i$ are layers drawn independently from a distribution $\Omega$, $L^{-1}_i$ and $F_0^{-1}$ are the inverses of $L_i$ and $F_0$, and $P_i$ are  $d+1$ layers of uniformly random Pauli operators, which twirl the errors.
The ideal output of circuit $C$ is a randomized bit string $s_C$ that is efficiently computable.
Given $n_s$ executions of circuit $C$, let $h_k$ be the frequency of outcomes at Hamming distance $k$ from $s_C$. 
The observed polarization is~\cite{Proctor2022MRB}
\begin{equation}
  S_C=\frac{D^2}{D^2-1}\sum_{k=0}^{w}\Bigl(-\tfrac12\Bigr)^{k}h_k-\frac{1}{D^2-1},
  \label{eq:polarization}
\end{equation} 
where $w$ is the number of qubits, $D=2^w$, and $\cw\equiv(D^2-1)/D^2$. 
Linearity in the outcome frequencies implies $S_C$ is an unbiased estimator. 
Moreover, since $(-\tfrac12)^k\ge-\tfrac12$, any observed polarization, including a single-shot one, lies in
\begin{equation}
  S_C\in[\smin,1],\qquad \smin=-\frac{D^2/2+1}{D^2-1}.
  \label{eq:range}
\end{equation}
For example, $\smin=-1$ for $w=1$, $-0.6$ for $w=2$, and tends to $-\tfrac12$ for large $w$.
Standard MRB fits the mean polarization
\begin{equation}
  F(d)\equiv\E_C[S_C]=A\,p^{d}
  \label{eq:expmodel}
\end{equation}
by least squares. 
The constant $A$ absorbs state-preparation-and-measurement (SPAM) errors, and the model has no constant offset. 
The fitted decay rate $p$ is the polarization of an effective depolarizing layer, from which we can compute all metrics in Table~\ref{tab:metrics}. 
\subsection{Error metrics}
\label{sec:metrics}

The mean polarization $F(d)$ and the average decay per layer between two depths defined in Section~\ref{sec:window} do not require an exponential-decay model. 
All others are monotonic functions of $p$, $w$, $D$, and the number $n_2$ of two-qubit gates per layer, which is usually fixed by design. 
The layer error rate~\cite{Proctor2022MRB} $\rOm=\cw(1-p)$
is the process infidelity of a $w$-qubit depolarizing channel with polarization $p$. 
The layer process fidelity $1-\rOm=[1+(D^2-1)p]/D^2$ uses the same conversion as layer-fidelity benchmarking applied to direct-RB decays~\cite{McKay2023LayerFidelity}. 
Per-qubit and per-gate metrics are normalized versions of $1-\rOm$. 
IBM defines layer fidelity on a qubit chain split into two disjoint layers $\mathcal{L}_A, \mathcal{L}_B$ with $\mathrm{LF}=F_AF_B$. 
Taking $\Omega$ uniform over $\{\mathcal{L}_A, \mathcal{L}_B\}$ with $|\mathcal{L}_A| = |\mathcal{L}_B|=n_2$ reproduces the mirror construction of \cite{McKay2023LayerFidelity}. 
The chain's layer fidelity is then $(1-\rOm)^2$, and its EPLG is $1-(1-\rOm)^{1/n_2}$. 
The two protocols, direct RB on subsystems and mirror circuits on the whole chain, agree to first order in the error rates \cite{McKay2023LayerFidelity}. 
IBM also reports a measurable discrepancy between mirror circuits with and without the Pauli layers required by the MRB analysis~\cite[Apps.~A and B]{McKay2023LayerFidelity}.
Dressed layers apply uniformly random single-qubit Clifford gates to every qubit before the CZ layer, as in MRB of universal gate sets \cite{Hines2023MRBUniversal}.
Like IBM's layer fidelity, this adds single-qubit errors to the layer while maintaining the set closed under inversion  \cite{Proctor2022MRB, Hines2023MRBUniversal}.
All metrics lose their physical interpretation when the exponential assumption is not justified because $p$ is undefined.  

\begin{table*}[t]
\caption{MRB error metrics as a function of the decay rate, $p$. The right column shows the required assumptions:  independent circuit sampling from a device that may drift but does not respond to earlier outcomes, with $F(d)$ the mean averaged over the run (A1) and exponential decay ($\Hexp$).}
\label{tab:metrics}
\begin{ruledtabular}
\begin{tabular}{llll}
Metric & Definition & Reference & Assumptions\\
\hline
Mean polarization at depth $d$ & $F(d)$ & \cite{Proctor2022MCFE, Proctor2022Capabilities, QuantinuumBenchmarks} & (A1)\\
Average decay over depths $a<b$; $g(\bar p_{ab})$ for every $g$ below & $\bar p_{ab}=[F(b)/F(a)]^{1/(b-a)}$ & this work & (A1)\\
\hline
Layer error rate (EPL) & $\rOm=\cw(1-p)$ & \cite{Proctor2022MRB,Hines2023MRBUniversal,Tong2024GADD} & (A1), $\Hexp$\\
Layer process fidelity & $1-\rOm$ & \cite{McKay2023LayerFidelity,EPCL2026} & (A1), $\Hexp$\\
Average layer infidelity & $\frac{D}{D+1}\rOm$ & \cite{EPCL2026} & (A1), $\Hexp$\\
Error per layer per qubit & $1-(1-\rOm)^{1/w}$ & \cite{IQM2024Garnet,Hashim2024Tutorial} & (A1), $\Hexp$\\
Error per layered gate (EPLG) & $1-(1-\rOm)^{1/n_2}$ & \cite{McKay2023LayerFidelity} & (A1), $\Hexp$\\
Average-gate version of EPLG & $\frac45[1-(1-\rOm)^{1/n_2}]$ & spec-sheet comparison & (A1), $\Hexp$\\
\end{tabular}
\end{ruledtabular}
\end{table*}

\label{sec:scope}Quantities reported from MRB data that rest on assumptions the data cannot check cannot be certified by our approach.
For example, true layer infidelity relates $\rOm$ to the average process infidelity $\epsilon_\Omega$ of Pauli-dressed layers, using $\epsilon_\Omega/2 \lesssim\rOm \lesssim\epsilon_\Omega$ to leading order \cite{Proctor2022MRB}.
The inequality comes from assuming Markovian, Pauli-twirled noise and a layer-composition approximation. 
Similarly, isolated-gate infidelities assume a layer's errors factorize so we can read EPLG as isolated single-gate errors. 
IBM's EPLG carries the same caveat.
Finally, factoring out crosstalk requires comparing $\rOm$ across qubit subsets with a crosstalk-free prediction~\cite{Hines2023MRBUniversal}, which assumes error models that go beyond \eqref{eq:expmodel}. 
Extra assumptions or uncertified additional models may compromise validity even when \eqref{eq:expmodel} is correct.

\subsection{Assumptions}
\label{sec:assumptions}

Fix a depth $d$ and let $S_1,\dots,S_N$ be the polarizations of the corresponding $N=N_d$ circuits. We make the following assumption.
\begin{assumption}[A1]
    \label{assumption a1}
    The circuits are sampled independently. 
    The device may change during the run but independently of the outcomes of earlier circuits. 
\end{assumption}
At any depth, let $F_i(d)$ be the mean polarization of a random depth-$d$ circuit at the time circuit $i$ runs.
Under (A1), $F_i(d)$ is also the mean of $S_i$ given the outcomes of all circuits run before it, and $F_1(d),\dots, F_N(d)$ depend on the device's time profile and not on the data.
We focus on the \emph{run-averaged} mean polarization
\begin{equation}
  \bar F(d)=\frac1N\sum_{i=1}^{N}F_i(d),
  \label{eq:runavg}
\end{equation}
which equals $F(d)$ when the device is stable. Independence holds by construction, because circuits are sampled independently. 
Drift is allowed in any form, slow or fast. 
The assumption excludes only adaptive devices whose state depends on the results of previously run circuits. 
We interleave the depths in the run order by running circuit $1$ at every depth, then circuit $2$, and so on. 
The averages in Eq.~\eqref{eq:runavg} are taken over the same time profile at all depths, which implies the average polarizations $\bar F(d)$ and their ratios are comparable for any $d$. 
Importantly, we avoid assumptions on the distribution of $S_i$, which may be non-Gaussian, highly skewed, or multimodal.
In particular, we allow a few circuits to be much worse than the rest.

\subsection{Polarization bounds (per depth and per window)}
\label{sec:betting}

At each depth, let $Y_i=(S_i-\smin)/(1-\smin)\in[0,1]$, $\mu_i=(F_i(d)-\smin)/(1-\smin)$, and $\bar\mu_d=(\bar F(d)-\smin)/(1-\smin)$. 
For a candidate mean $m\in(0,1)$, define the \emph{capital processes}
\begin{equation}
  K^{\pm}_d(m)=\frac1K\sum_{k=0}^{K-1}\ \prod_{i=1}^{N}\Bigl(1\pm\lambda^{\pm}_k(m)(Y_i-m)\Bigr),
  \label{eq:capital}
\end{equation}
where 
\begin{equation}
  \begin{aligned}
  &\lambda^{+}_k(m)=\min\Bigl\{\lambda_k,\ \frac{c}{m}\Bigr\},\quad
  \lambda^{-}_k(m)=\min\Bigl\{\lambda_k,\ \frac{c}{1-m}\Bigr\},\\
  &\lambda_k=\sqrt{\frac{2\log(2|\Dset|/\delta_0)}{\sigma_k^2N}},\qquad \sigma_k=2^{-1-k/2},
  \end{aligned}
  \label{eq:bets}
\end{equation}
$c=3/4$, a truncation level also used in \cite{WaudbySmithRamdas2024}, $K=17$ and $\delta_0=0.05$. 
The \emph{bets} $\lambda_0, \dots, \lambda_{K-1}$ are fixed before the data are seen (the caps depend only on $m$) and are approximately growth-optimal when the circuit polarizations have standard deviation $\sigma_k$.
The grid runs from the largest possible value, $1/2$, to $1/512$.
The mixture over the grid lets the capital follow the best of these bets at a cost of at most $\log K$ in log-capital. 
The caps, $\tfrac{c}{m}$ and $\tfrac{c}{1-m}$, keep
every factor at least $1-c$ for any $Y_i\in[0,1]$.
This is enough to guarantee the capital is positive. The reference level $\delta_0$ only tunes the bets: it is not the significance level, and it is fixed before the data are seen. 
Let $K_d(m)=\tfrac12[K_d^+(m)+K_d^-(m)]$. 
Then
\begin{equation}
  \E\bigl[K_d(\bar\mu_d)\bigr]\le1 .
  \label{eq:evalue}
\end{equation}
Fix a bet $\lambda$ that does not depend on the data, and let $\mathcal{F}_{i-1}$ be the outcomes of the circuits run
before circuit $i$. By (A1), $\E[1+\lambda(Y_i-\bar\mu_d)\mid\mathcal{F}_{i-1}]=1+\lambda(\mu_i-\bar\mu_d)$, a number, so
conditioning on $\mathcal{F}_{N-1}$, then $\mathcal{F}_{N-2}$, and so on, gives
\begin{equation}
  \begin{aligned}
  \E\prod_{i=1}^{N}\bigl(1+\lambda(Y_i-\bar\mu_d)\bigr)
  &=\prod_{i=1}^{N}\bigl(1+\lambda(\mu_i-\bar\mu_d)\bigr)\\
  &\le\exp\Bigl(\lambda\sum_{i=1}^{N}(\mu_i-\bar\mu_d)\Bigr)=1,
  \end{aligned}
  \label{eq:drift}
\end{equation}
where the inequality applies $1+x\le e^x$ to each factor, all of which are nonnegative because of the caps. 
The bound implies that $K_d(m)$ is an \emph{e-value} \cite{WaudbySmithRamdas2024, VovkWang2021} for the hypothesis $\bar F(d) =\smin+(1-\smin)m$.
Large values of $K_d(m)$ are evidence against the hypothesis. Because the mixture over the grid adapts to the spread of the data, these e-values give much narrower intervals than fixed-range concentration bounds such as Hoeffding's inequality \cite{Hoeffding1963}.

\begin{proposition}[Mean bounds]
\label{prop:mean}
Under (A1), for every $\delta\in(0,1)$ and every $\{N_d\}$, the intervals
\begin{equation}
  C_d(\delta)=\bigl\{\smin+(1-\smin)m:\ K_d(m)<|\Dset|/\delta\bigr\},
\end{equation}
$d\in\Dset$, contain all $\bar F(d)$ simultaneously with probability at least $1-\delta$, whatever the drift.
\end{proposition}

\begin{proof}
Markov's inequality and \eqref{eq:evalue} give $\Prob(K_d(\bar\mu_d)\ge|\Dset|/\delta)\le\delta/|\Dset|$. A union bound over depths completes the proof.
\end{proof}

The intervals $C_d(\delta)$ certify the circuit-level metrics in the first two lines of Table~\ref{tab:metrics} without assuming any decay model.
Since the bets $\lambda_k(m)$ depend on $m$ only through the caps, each factor of every term of $K_d^+$ is non-increasing in $m$, and each factor of every term of $K_d^-$ is non-decreasing. 
We let $[L_d,U_d]$ be the smallest interval containing $C_d(\delta)$.
Since the bets do not depend on $\delta$, the intervals are nested in $\delta$.

\emph{Average decay over a range of depths.}\label{sec:window} 
In what follows, we use $F(d)$ to denote the run-averaged mean $\bar F(d)$.
Two-sided bounds on the polarization per layer $p_d$ that random depth-$d$ circuits effectively experience ($d>0$), defined by $F(d)=A\,p_d^d$, require knowing $A$: without it, $L_d^{1/d}$ is a lower bound only if $A\le1$, and $U_d^{1/d}$ an upper bound only if $A\ge1$. 
Using per-layer ratios, we can cancel the dependence on $A$ and obtain two-sided per-layer rates valid in any prescribed depth range. 
For depths $a<b$ in $\Dset$, let
\begin{equation}
  \bar p_{ab}=\Bigl(\frac{\max\{F(b),0\}}{F(a)}\Bigr)^{1/(b-a)}.
  \label{eq:window}
\end{equation}
Formally, $\bar p_{ab}$ is the polarization of a fixed depolarizing layer that, repeated $b-a$ times, turns $F(a)$ into $F(b)$.

\begin{proposition}[Average decays]
\label{prop:window}
On the event of Proposition~\ref{prop:mean}, for every pair $a<b$ in $\Dset$ with $L_a>0$, 
\begin{equation}
  \Bigl(\frac{\max\{L_b,0\}}{U_a}\Bigr)^{1/(b-a)}\le\bar p_{ab}\le\Bigl(\frac{\max\{U_b,0\}}{L_a}\Bigr)^{1/(b-a)},
  \label{eq:windowbounds}
\end{equation} 
hold with probability at least $1-\delta$.
\end{proposition}

\begin{proof}
On the event, $0<L_a\le F(a)\le U_a$ and $L_b\le F(b)\le U_b$.
As \eqref{eq:window} is non-decreasing in $F(b)$ and non-increasing in $F(a)$, the bounds hold with the event's probability $1-\delta$.
\end{proof}

Under an exponential model, $\bar p_{ab}=p$ for every pair, so \eqref{eq:windowbounds} automatically certifies the metrics in Table~\ref{tab:metrics}. 
If the exponential model is not justified, $\bar p_{ab}$ remains a well-defined property of the run:
\emph{the average error per layer that random circuits experience between depths $a$ and $b$.} Because the bounds hold for all pairs at once, the range of depths to report may be chosen after seeing the data, without compromising the bound validity. 
They are wider than intervals that assume the exponential decay, since the assumption injects external information into the computation. 

\subsection{Testing the exponential model}
\label{sec:test}

Propositions \ref{prop:mean} and \ref{prop:window} certify depth-specific error rates that hold without decay assumptions.
Fit-based metrics require
\begin{equation}
  \Hexp:\ \exists\,A\in\mathbb{R},\ p\in[0,1]:\ F(d)=A\,p^{d}\ \ \forall d\in\Dset
\end{equation}
to produce depth-independent estimates.
Here we certify the exponential-decay assumption using a ratio-based testing-by-betting strategy that produces a valid p-value for $\Hexp$.
We start by observing that $\Hexp$ implies
\begin{equation}
  F(d')=r\,F(d),\qquad r=p^{\,d'-d},
  \label{eq:ratio}
\end{equation}
for every pair $d<d'$. 
Assume $N_d=N$ for all $d \in \Dset$. 
For each such pair, match the circuits of depths $d$ and $d'$ by a random permutation fixed in advance and let $Z_i(r) = S_{d',i} - r\,S_{d,i}$, $i=1, \dots, N$. 
To bet against \eqref{eq:ratio} as in the previous section, we define the capital
\begin{equation}
  K^{\pm}_{dd'}(p)=\frac1K\sum_{k=0}^{K-1}\prod_i\Bigl(1\pm\lambda_k\,Z_i\bigl(p^{\,d'-d}\bigr)\Bigr)\label{eq:pairCapital}
\end{equation}
where $0\le\lambda_k\le\tfrac{c}{1-\smin}$ belong to the grid of \eqref{eq:bets} with $\sigma_k$ scaled by
$1-\smin$ (the range of $Z$) and $|\Dset|$ replaced by the number of pairs $|\mathcal{P}|=|\Dset|(|\Dset|-1)/2$, where $\mathcal{P}$ is the set of pairs $d<d'$.
Each bet is now capped at $c/(1-\smin)$. 
Each circuit enters the product once and linearly. Taking conditional expectations in reverse run order as for $\bar F(d)$ above, (A1) ensures we can replace every $S$ by its mean.  
The expected capital is bounded by 
$\exp(\pm\lambda_k N[\bar F(d')-r\bar F(d)])$ as in \eqref{eq:drift} and therefore an e-value if $\bar F(d')=r\,\bar F(d)$. 
Since $|Z_i|\le1-\smin$ for every $r\in[0,1]$, the cap keeps every factor at least $1-c>0$, and averaging over pairs gives the \emph{averaged e-ratio}
\begin{equation}
  E(p)=\frac{1}{|\mathcal{P}|}\sum_{(d,d')\in\mathcal{P}}\tfrac12\bigl[K^+_{dd'}(p)+K^-_{dd'}(p)\bigr].
  \label{eq:jointE}
\end{equation}
At the true $p=p^\star$, each term is an e-value, so their average is again an e-value~\cite{VovkWang2021}, even though the pairs share data and are therefore dependent\footnote{Combining e-values is much more straightforward than combining p-values, which is a main motivation for their use in multiple hypothesis testing. A product of e-values, however, is not in general a valid e-value when they share data.}. 
Since $\E[E(p^\star)]\le1$ and $\min_pE(p)\le E(p^\star)$, the minimum $\min_pE(p)$ is itself an e-value for $\Hexp$.
Finally, we convert $\min_pE(p)$ into a valid p-value for $\Hexp$ using Markov's inequality~\cite{VovkWang2021}.
Let $\mathcal{H}_0$ be the set of all joint distributions such that (A1) holds at every depth, with values in $[\smin, 1]$, and the run-averaged means satisfy $\Hexp$. Then:

\begin{proposition}[Valid p-value]
\label{prop:test}
For every $\delta\in(0,1)$ and every $N\ge1$, 
\begin{equation}
  \hat p=\min\Bigl\{1,\ \Bigl[\min_{p\in[0,1]}E(p)\Bigr]^{-1}\Bigr\}
  \label{eq:pvalue}
\end{equation}
is a valid p-value of $\Hexp$, that is
\begin{equation}
  \sup_{P\in\mathcal{H}_0}\ \Prob_P(\hat p\le\delta)\ \le\ \delta .
\end{equation}
\end{proposition}

\begin{proof}
Fix $P\in\mathcal{H}_0$ with decay $p^\star$. Then $\hat p\le\delta$ implies $E(p^\star)\ge1/\delta$. Since $\E[E(p^\star)]\le1$, Markov's inequality bounds its probability by $\delta$, for every $N_d$ and uniformly in $P$.
\end{proof}

Estimating the p-value requires computing the minimum in \eqref{eq:pvalue}.
Evaluating $E$ on a grid is not enough, because a grid can only overestimate a minimum and would make the test anti-conservative. 
Since the bets do not depend on $p$, however, the logarithm of each term, $\sum_i\log(1\pm\lambda_k Z_i(r))$, is concave in $r$ (as the sum of the logarithms of affine functions of $r$), so on each cell $[p_j,p_{j+1}]$ of a grid $0=p_0<\dots<p_R=1$ it attains its minimum at an endpoint.
The monotonicity of the map $p\mapsto p^{d'-d}$ and bounding each term $K^\pm_{dd',k}$ of Eq.~\eqref{eq:pairCapital} (the product for bet $\lambda_k$) before averaging over the grid and the depth pairs give 
\begin{equation}
  \begin{split}
  E(p)\ \ge\ \underline{E}_j=\frac{1}{2K|\mathcal{P}|}\sum_{(d,d')}\sum_{k}\Bigl[&\min_{q\in\{p_j,p_{j+1}\}}K^+_{dd',k}(q)\\
  +&\min_{q\in\{p_j,p_{j+1}\}}K^-_{dd',k}(q)\Bigr]
  \end{split}
  \label{eq:gridbound}
\end{equation}
for any data, and every $p\in[p_j,p_{j+1}]$, $j \in \{0, \dots, R-1\}$.
Taking the minimum over $j \in \{0, \dots, R-1\}$ gives a conservative $\hat p$ at any grid resolution, with the $E(p)$ reached in the limit of an infinitely fine grid. 
The 1D exhaustive search over the grid takes a few seconds on a laptop. 

Three remarks help interpret the validity result. 
i) A small $\hat p$ means that no exponential $Ap^d$ fits the means at the sampled depths, but does not say \emph{which} RB assumption failed, and a large $\hat p$ does not establish $\Hexp$ (only says $\Hexp$ cannot be rejected).
ii) The test uses only \eqref{eq:ratio}, so it is valid for any real amplitude, not only if $A \leq 1$. 
The test needs $|\Dset|\ge3$, since any two depths can be fitted exactly. 
iii) Under drift, the test is a test of the run-averaged means. 
Since the average of exponentials with drifting rates is non-exponential, the test may reject $\Hexp$. 
Comparing the certified rates in consecutive time blocks of the run may reveal whether drift is the main cause of the detected non-exponentiality.

\subsection{Consistency}
\label{sec:consistency}
A test is consistent if, whenever the null hypothesis is false, it rejects with probability tending to one as the number of circuits grows. 
Betting tests of a single mean have this property. 
For i.i.d.\ data, if the true mean differs from the tested value, a bet on the correct side wins on average, and the capital grows without bound \cite{ShekharRamdas2024TwoSample}. 
Our test goes beyond usual testing-by-betting approaches.  
It must reject \emph{every exponential}, which requires controlling $\min_pE(p)$, not $E$ at a single $p$. 
Moreover, bets must be fixed before seeing the data to make the procedure robust under hardware drift. 
The following proposition shows that the test is consistent nonetheless, drift included.
\begin{proposition}[Consistency]
\label{prop:consistency}
Fix the depths, $\delta$, $\delta_0$ and $c$, and let $N_d=N$. Assume (A1), and that the run-averaged means stay away
from every exponential: for some $m>0$ and all $N$,
\begin{equation}
  \min_{p\in[0,1]}\ \max_{(d,d')\in\mathcal{P}}\bigl|\bar F(d')-p^{\,d'-d}\bar F(d)\bigr|\ \ge\ m .
  \label{eq:sep}
\end{equation}
Then $\Prob(\hat p\le\delta)\to1$ as $N\to\infty$.
\end{proposition}
The proof is in App.~\ref{app:consistency}.

\subsection{Testing other decay models}
\label{sec:models}

The test in Section \ref{sec:test} is specific to the exponential model.
Using $F(b)/F(a)$ to compute $p^{b-a}$ exploits the specific structure of \eqref{eq:expmodel}.
Models proposed for leakage \cite{WoodGambetta2018, ChasseurWilhelm2015}, gate-dependent noise \cite{Wallman2018GateDependent}, or memory \cite{FigueroaRomero2021} have different structure and cannot be tested straightforwardly using \eqref{eq:pvalue}.  
As sums of exponentials or other families, all these models are linear in the amplitudes.
Equivalently, they can be written as 
$F(d)=\sum_k A_k\,g_k(d;\theta)$, with known functions $g_k$ and rates $\theta$. 
For such a family $\mathcal{M}$, we use the per-depth intervals of Proposition \ref{prop:mean} directly and reject the model hypothesis if no member
passes through every interval,
\begin{equation}
  \nexists\,(\theta,A):\quad L_d\le\textstyle\sum_k A_k\,g_k(d;\theta)\le U_d\quad\forall d\in\Dset .
  \label{eq:feasibility}
\end{equation}
For fixed $\theta$, the condition is a linear feasibility problem in the amplitudes.
A grid search over $\theta$ then produces confidence sets for $\theta$ alone. 
If the true $F$ belongs to $\mathcal{M}$, it satisfies every constraint on the event of Proposition \ref{prop:mean}, so \eqref{eq:feasibility} rejects a true model with probability at most $\delta$.
Furthermore, if the test is passed, the feasible intervals are non-empty and cover the true rates with
probability at least $1-\delta$. 
The check is expected to be less powerful than the e-ratio test, which compares depths in pairs
rather than through simultaneous intervals.
This is the price to pay for the greater generality. We apply it to one and
two exponentials, $F(d)=A_1p_1^d+A_2p_2^d$, in Sec.~\ref{sec:res-hw}.

\subsection{Intervals for the error metrics}
\label{sec:intervals}

For any $\delta$, the set
\begin{equation}
  \mathcal{R}(\delta)=\{p\in[0,1]:\ E(p)<1/\delta\},
\end{equation}
is non-empty exactly when $\hat p>\delta$ and is covered by the union of the grid cells with
$\underline{E}_j<1/\delta$. 
Let $p^{\downarrow}$ and $p^{\uparrow}$ be the lowest and highest endpoints of these cells, and let $g(p)$ be any monotonic function of $p$. 
Then, 
\begin{equation}
  \Prob\bigl(\hat p>\delta\ \text{and}\ g(p^\star)\notin g([p^{\downarrow},p^{\uparrow}])\bigr)\le\delta ,
\end{equation}
that is, the probability that the test passes ($\hat p>\delta$) \emph{and} some interval misses is at most $\delta$.
This follows directly from the probability of the event $\{E(p^\star)<1/\delta\} = \{p^\star\in\mathcal{R}(\delta) \}$ and the monotonicity of $g$, which guarantees $p^\star\in[p^{\downarrow},p^{\uparrow}]$.

The testing-by-betting strategy converts a multiple-hypothesis test into a single test, which can be certified by a single e-value.
Every fit-based metric in Table \ref{tab:metrics} is monotonic in $p$ and is automatically certified.
By definition, the probability of \emph{reporting} a wrong interval is at most $\delta$. 
When the decay is not exponential, the true decay rate, $p^\star$ above, is undefined and these intervals have no target.

\subsection{Departures from exponentiality}
\label{sec:fallback}

When $\hat p\le\delta$, the fit-based metrics are undefined.
Analogously to the general test described in Section \ref{sec:models}, we may use the per-depth intervals to quantify how far the data are from any exponential. 
Let $\eta\ge0$ and consider the polygon
\begin{equation}
  \Theta_\eta=\left\{(a,b):
  \begin{aligned}
    &a\le0,\ b\le0,\\
    &a+d\,b\ge\log L_d-\eta d\ \ \forall d:\,L_d>0,\\
    &a+d\,b\le\log U_d+\eta d\ \ \forall d\in\Dset
  \end{aligned}\right\},
  \label{eq:Theta0}
\end{equation}
where $\Theta_\eta=\emptyset$ if any $U_d\le0$. The constraint $a\le0$ assumes $A\le1$, unlike the e-ratio test.
Solving $\eta_{\mathrm{lo}}=\min \{\eta\ge0:\Theta_\eta\neq\emptyset\}$ is a linear
program in $(a,b,\eta)$. 
Let $\eta^\star$ be the smallest $\eta$ for which some exponential $e^{a+db}$, with $a,b\le0$, lies within $\pm\eta d$ of $\log F(d)$ at every depth. 
On the event of Proposition \ref{prop:mean}, that exponential lies in $\Theta_{\eta^\star}$ with probability at least $1-\delta$.
This implies $\Prob(\eta^\star\ge\eta_{\mathrm{lo}})\ge1-\delta$. % 
Inverting the test, $\cw\,\eta_{\mathrm{lo}}$ is a certified lower bound on the per-layer error that no exponential can explain, in the spirit of wildcard error~\cite{BlumeKohout2020Wildcard}.
The distance from exponential decay can also serve as an objective for device settings as in  \cite{Tong2024GADD}.

% =====================================================================
\section{Results}
\label{sec:results}
% =====================================================================

\subsection{Hardware runs}
\label{sec:res-hw}

\emph{Devices and circuits.} We ran on Rigetti's Cepheus-1-108Q and on IBM's Kingston, a $156$-qubit Heron r2 processor. 
On both devices, the CZ is native and single-qubit Cliffords are compiled to $R_Z(k\pi/2)$ and $R_X(\pi/2)$ ($\sqrt X$ on Kingston). 
All circuits run as generated: in verbatim boxes on Cepheus, and on Kingston with barriers between layers, no compiler optimization, and dynamical decoupling and Pauli twirling switched off, with a check that every compiled circuit applies the generated gates in the generated order. 
Each layer applies a random single-qubit Clifford to every qubit and CZs on alternate edges of a chain (Sec.~\ref{sec:metrics}). 
Pauli layers of Eq.~\eqref{eq:circuit} are merged into the neighbouring Cliffords, except the central one, which runs as a separate layer to twirl the two central CZ layers.
We chose the qubit chains from the provider's calibration by maximizing $\sum\log(1-e)$ over their CZ and readout errors, among qubits that passed a health check run just before each experiment where we checked circuits of single-qubit gates only, flagging any qubit read correctly in fewer than $90\%$ of shots. 
We interleaved depths as in Section \ref{sec:assumptions}, and recorded the time at which each circuit's result was written.

\emph{Design.} Each run followed a plan fixed before submission. 
At $w=3$ the depths are $\{0,2,4,\dots,128\}$ with
$3000$ circuits per depth.
At $w=7$ and $w=51$ they are $\{0,2,4,8,16\}$ with $4480$ circuits per depth.
Every circuit has $30$ shots. 
Two analyses were pre-specified, at all depths and for $d\ge2$; we set $\delta=0.025$ for each so that both hold jointly at $0.05$. 
On Cepheus at $w=7$ the device ran slowly, and we cancelled the $16$ of $240$ program sets that had
not completed after $15$~h. 
Completion depended on the queue, and not on the outcomes.
The finished batches produced $4480$ circuits per depth in total. 
We ran shorter pilot runs to choose chains and designs. 
They revealed that longer chains were out of reach: at $w=101$ on Kingston, readout alone leaves $F(0)=0.064$, and on Cepheus two runs at $w=11$
stopped on qubit faults that the calibration did not show.

\begin{table*}[t]
\caption{Main hardware runs at $\delta=0.025$ each. $\hat p$ is the p-value of the averaged e-ratio test (Proposition~\ref{prop:test}) for all depths and for $d\ge2$. $\cw\eta_{\mathrm{lo}}$ is the certified lower bound on the per-layer departure from any exponential (Sec.~\ref{sec:fallback}). 
EPLG columns (average-gate EPLG, \%) report the certified average decays (Proposition~\ref{prop:window}) over the first window $[0,2]$, the last window, and all depths.
Gaussian is the weighted least-squares fit to all depths with its $95\%$ interval. Markovian is the prediction from the provider's calibration over the last window. 
A lower end of $0$ means that the upper bound on $\bar p$ exceeds $1$.}
\label{tab:summary}
\begin{ruledtabular}
\begin{tabular}{lcccccccc}
 & \multicolumn{2}{c}{$\hat p$} & $\cw\eta_{\mathrm{lo}}$ & \multicolumn{3}{c}{Certified EPLG (\%)} & Gaussian & Markovian\\
Run & all & $d\ge2$ & (\%) & $[0,2]$ & last & all depths & fit (\%) & (\%)\\\hline
Cepheus, $w=3$ & $2\times10^{-29}$ & $1\times10^{-15}$ & $0.73$ & $[2.62,3.69]$ & $[1.22,1.52]$ & $[1.38,1.49]$ & $1.58\pm0.01$ & $1.40$\\
Cepheus, $w=7$ & $2\times10^{-31}$ & $7\times10^{-5}$ & $1.79$ & $[3.01,3.92]$ & $[1.50,1.90]$ & $[1.97,2.14]$ & $2.12\pm0.03$ & $1.51$\\
Kingston, $w=3$ & $7\times10^{-8}$ & $2\times10^{-4}$ & $0.009$ & $[0,1.81]$ & $[0.33,0.44]$ & $[0.39,0.44]$ & $0.417\pm0.007$ & $0.38$\\
Kingston, $w=7$ & $5\times10^{-16}$ & $0.007$ & $0.29$ & $[0.46,0.73]$ & $[0.18,0.27]$ & $[0.28,0.32]$ & $0.295\pm0.007$ & $0.22$\\
Kingston, $w=51$ & $1\times10^{-21}$ & $1\times10^{-4}$ & $2.7$ & $[0.56,0.71]$ & $[0.26,0.35]$ & $[0.36,0.39]$ & $0.412\pm0.007$ & $0.30$\\
\end{tabular}
\end{ruledtabular}
\end{table*}

\begin{figure*}[t]
\includegraphics[width=\textwidth]{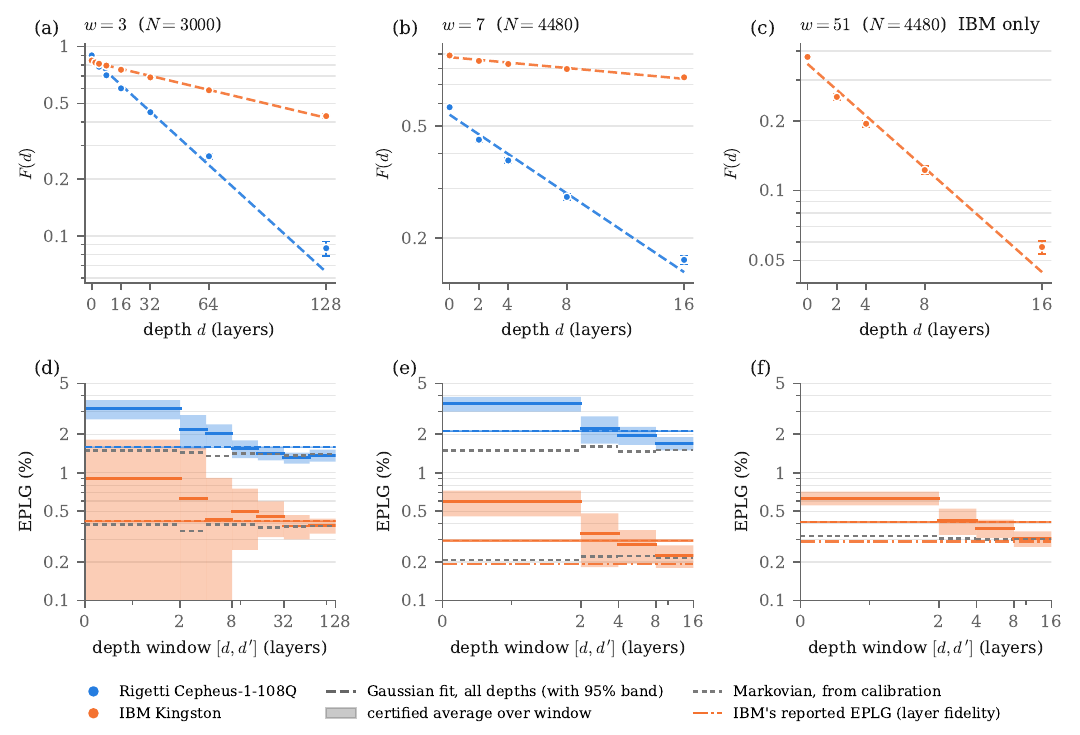}
\caption{Main runs on Rigetti Cepheus-1-108Q (blue) and IBM Kingston (orange) at $w=3$ ($3000$ circuits per depth), $w=7$ and $w=51$ ($4480$; Kingston only at $w=51$). 
(a--c) Mean polarization (logarithmic scale) per depth with its certified interval (Proposition~\ref{prop:mean}, most are smaller than the markers) and the Gaussian-weighted least-squares fit to all depths (dashed).
(d--f) Certified average decay between consecutive depths (Proposition~\ref{prop:window}), as average-gate EPLG on a logarithmic scale.
Boxes span each window and its certified range, and solid lines mark the point estimates. 
Coloured dashed lines are the EPLG of the Gaussian fit, with its $95\%$ interval as a band (narrower than the line at this scale). 
Grey dotted lines represent the same quantity for the same circuits simulated with each provider's calibrated errors as Markovian Pauli channels. 
Orange dash-dotted lines show IBM's reported EPLG from layer fidelity on its  $7$- and $51$-qubit chains, on the run day. 
The window axis is logarithmic beyond $d=2$. Certified intervals hold jointly with probability at least $0.975$ per run.}
\label{fig:hw}
\end{figure*}

\emph{Certified rates.} Both pre-specified analyses reject exponential decay in all five runs (Table \ref{tab:summary}). 
The certified error per layer is highest over the first two layers and falls with depth (Fig.~\ref{fig:hw}, Tables \ref{tab:hw} and \ref{tab:ibm}). Wherever the windows resolve it, the first window exceeds the last by a factor of two to three. 
On Cepheus at $w=3$, the rate levels off at $d\approx16$, while at $w=7$ it is still falling at the deepest depth. 
On Kingston, the departure is smaller. 
At $w=3$, the early windows are too wide to locate it, although the test rejects. 
At $w=7$ and $w=51$, the pattern seen on the Cepheus runs returns. 
For $d\ge2$, exponential decay is still rejected in every run, but its size is bounded away from zero only on Cepheus at $w=3$ ($\cw\eta_{\mathrm{lo}}\ge0.18\%$ per layer) and on Kingston at $w=51$ ($\ge0.013\%$). The first-layer excess error is not due to a subset of poor circuits because the $S_C$ distribution has no heavy lower tail at any depth.
On Cepheus at $w=3$, the excess error is strongest on the middle qubit, which contributes to every CZ layer (bit-polarization decay $0.965$ per layer between $d=0$ and $2$, against $0.984$ beyond $d=64$).
At $w=7$, on both devices, no single qubit
shows it, and it appears only in the polarization of the whole chain. 
A better investigation of the role of the first-layer excess error is left to future work.
Outside the plan, the test rejects every depth
range of the Cepheus $w=3$ run that starts below $16$ and accepts every range that starts at $16$ or later. Choosing these ranges after seeing the data compromises the statistical guarantees of these fit-based intervals. 
Window rates in Table~\ref{tab:hw}, however, remain valid by construction for every range at once.

\begin{table}[t]
\caption{Cepheus-1-108Q, chain $101$--$102$--$103$, $3000\times30$ per depth. 
Certified mean polarizations (Proposition~\ref{prop:mean}) and certified average decays from each depth to the next (Proposition~\ref{prop:window}), with the average-gate EPLG they imply ($n_2=1$). 
All intervals hold jointly with probability at least $0.975$. 
The last two rows are the average decays over $16$--$128$ and over all depths.}
\label{tab:hw}
\begin{ruledtabular}
\begin{tabular}{rccc}
$d$ & $F(d)$ & $\bar p_{d,d'}$, next $d'$ & EPLG (\%)\\\hline
$0$ & $[0.8931,0.9044]$ & $[0.9531,0.9668]$ & $[2.62,3.69]$\\
$2$ & $[0.8216,0.8347]$ & $[0.9641,0.9807]$ & $[1.52,2.83]$\\
$4$ & $[0.7759,0.7901]$ & $[0.9696,0.9794]$ & $[1.62,2.39]$\\
$8$ & $[0.6984,0.7138]$ & $[0.9773,0.9835]$ & $[1.30,1.79]$\\
$16$ & $[0.5939,0.6112]$ & $[0.9799,0.9841]$ & $[1.25,1.58]$\\
$32$ & $[0.4418,0.4596]$ & $[0.9817,0.9851]$ & $[1.18,1.44]$\\
$64$ & $[0.2548,0.2729]$ & $[0.9807,0.9845]$ & $[1.22,1.52]$\\
$128$ & $[0.0784,0.0935]$ & -- & --\\\hline
$16\to128$ & & $[0.9818,0.9836]$ & $[1.29,1.43]$\\
$0\to128$ & & $[0.9811,0.9825]$ & $[1.38,1.49]$\\
\end{tabular}
\end{ruledtabular}
\end{table}

\begin{table}[t]
\caption{IBM Kingston, $3000\times30$ per depth at $w=3$ (chain $147$--$148$--$149$) and $4480\times30$ at $w=7$ (chain $44$--$45$--$46$--$47$--$57$--$67$--$68$). 
Certified $F(d)$ and certified average EPLG from $d$ to the next depth, all-depths analysis at $\delta=0.025$ per run. 
A lower end of $0$ means that the upper bound on $\bar p$ exceeds $1$. 
The last row reports the average over all depths.}
\label{tab:ibm}
\begin{ruledtabular}
\begin{tabular}{rcccc}
 & \multicolumn{2}{c}{$w=3$} & \multicolumn{2}{c}{$w=7$}\\
$d$ & $F(d)$ & EPLG (\%) & $F(d)$ & EPLG (\%)\\\hline
$0$ & $[0.835,0.854]$ & $[0,1.81]$ & $[0.886,0.894]$ & $[0.46,0.73]$\\
$2$ & $[0.815,0.835]$ & $[0,1.57]$ & $[0.846,0.856]$ & $[0.18,0.48]$\\
$4$ & $[0.802,0.822]$ & $[0,0.91]$ & $[0.825,0.835]$ & $[0.19,0.36]$\\
$8$ & $[0.785,0.804]$ & $[0.25,0.75]$ & $[0.792,0.802]$ & $[0.18,0.27]$\\
$16$ & $[0.745,0.765]$ & $[0.31,0.60]$ & $[0.739,0.750]$ & --\\
$32$ & $[0.677,0.699]$ & $[0.30,0.47]$ & & \\
$64$ & $[0.578,0.599]$ & $[0.33,0.44]$ & & \\
$128$ & $[0.419,0.440]$ & -- & & \\\hline
all & & $[0.39,0.44]$ & & $[0.28,0.32]$\\
\end{tabular}
\end{ruledtabular}
\end{table}

\subsection{Comparison with fitted and calibrated rates}
\label{sec:res-compare}

\emph{Gaussian fits.} 
A Gaussian-weighted least-squares fit to all depths returns an EPLG with a $95\%$ interval of $\pm0.01$--$0.03\%$ in every run (Table~\ref{tab:summary}). Bootstrap intervals are similarly narrow ($[1.57,1.60]\%$ and $[2.09,2.15]\%$ on Cepheus at $w=3$ and $7$). 
On Cepheus at $w=3$ and on Kingston at $w=51$, the fitted value lies outside the certified average decay over the same depths, the quantity that the fit estimates when the decay is exponential. 
On Cepheus and Kingston at $w=7$, it lies inside that average but excludes the certified rates over both the
first and the last window.
A single rate with a tight error bar can misstate the error per layer by a factor of two. 
On Kingston at $w=3$, where the early windows are wide, the fit is consistent with every certified window. 
The $\chi^2$ statistic signals the problem ($p\approx10^{-282}$ and $5\times10^{-117}$ on Cepheus at $w=3$ and $7$, $5\times10^{-15}$ on Kingston at $w=3$) and provides no valid interval.

\emph{Markovian prediction from the calibration.} 
We simulated each run's own circuits with the provider's calibrated errors as Pauli channels: depolarizing errors per CZ edge and per single-qubit Clifford, and readout bit flips per qubit (the noise model of Amazon Braket's local device emulator~\cite{BraketEmulator2025}). 
In all five simulations, the test accepts exponential decay ($\hat p=1$). 
At large depth, the prediction matches the hardware (Table~\ref{tab:summary}, last column).
In the first two layers, the hardware exceeds it by at least a factor of $1.7$ wherever the windows resolve it ($[2.62,3.69]\%$ against $1.50\%$, $[3.01,3.92]\%$ against $1.50\%$, $[0.46,0.73]\%$ against $0.21\%$, and $[0.56,0.71]\%$ against $0.32\%$). 
The measured $F(0)$ is lower than predicted in every run, likely because readout errors during the runs exceeded the calibrated ones. 
Repeating the simulations with each run's own readout errors, measured on its depth-$0$ circuits and applied as an asymmetric confusion matrix,
reproduces $F(0)$ but leaves the decays exponential ($\hat p=1$): readout explains the loss at depth $0$, not the excess error of the first layers.

\emph{EPLG and the provider's CZ error.} 
At large depth the certified EPLG is $1.2$ to $2.6$ times the provider's CZ error ($1.29$--$1.43\%$ over $16$--$128$ against $0.55\%$ on Cepheus at $w=3$; $0.18$--$0.27\%$ against $0.15\%$ on Kingston at $w=7$). 
The difference is expected because layers also hold a single-qubit Clifford on every qubit and idle time, while  EPLG assigns the whole layer's error to its CZs. 
From Kingston's calibration for the $w=3$ chain, the CZ, single-qubit and idling contributions are $0.19\%$, $0.19\%$ and $0.02\%$ per layer, totalling $0.40\%$, against the certified $[0.39,0.44]\%$. 
On Cepheus, isolated single-qubit benchmarks plus idling during the CZ give $1.15$--$1.42\%$ and the simultaneous ones $1.40\%$, which are both inside the certified $[1.29,1.43]\%$. 
We use simulations to check whether the statistical analysis adds bias.
On simulated data with a CZ error of $0.187\%$ and no other error, we return $[0.182,0.196]\%$.
With $0.05\%$ added per single-qubit Clifford, which raises the true EPLG to $0.366\%$, the interval is $[0.354,0.376]\%$. 
IBM's layer-fidelity EPLG for its own $7$- and $51$-qubit chains on the same day, measured with the method of~\cite{McKay2023LayerFidelity}, $0.19\%$ and $0.29\%$, agrees with our certified last windows and with the Markovian prediction, and lies below our all-depth averages (Fig.~\ref{fig:hw}e,f).
Layer fidelity fitted over long sequences is insensitive to state preparation and measurement, so it tracks the steady-state rate.

\emph{Other decay models.} The feasibility check of Sec.~\ref{sec:models} rejects a single exponential in all five runs ($p\le10^{-12}$ on Cepheus at $w=3$ and $7$ and on Kingston at $w=51$; $2\times10^{-10}$ and $4\times10^{-4}$ on Kingston at $w=7$ and $3$), less strongly than the e-ratio test, as expected. 
It never rejects a sum of two exponentials ($p=1$
in all runs). 
With five to eight depths per run, the check cannot tell such a sum from other smooth decays, and the window rates remain the model-free summary.

\subsection{Simulations matched to the hardware}
\label{sec:res-sim}

\emph{Setups.} Five simulated setups reproduce the designs of the main runs (Rigetti-like and IBM-like at $w=3$ and $7$, IBM-like at $w=51$), with base error rates taken from each device's calibration. Five scenarios are added to each:
\begin{enumerate}
\item    Markovian noise with CZ errors spread log-normally over the edges; 
\item memory (a hidden bit per qubit applies a quasi-static $X$ after every layer); 
\item heating (all rates grow with the layer position); 
\item leakage (a flag per leaky qubit flips after each CZ layer, and a leaked qubit is misread); 
\item and an early transient, $p(t)=p\,[1+2e^{-(t-1)/2}]$ for the $t$-th layer of each circuit, set to reproduce the hardware windows \footnote{Point estimates
$3.45\to2.29\to1.72\to1.55\%$ in the Rigetti-like $w=7$ setup, against $3.46\to2.2\to2.0\to1.7\%$ on hardware.}. 
\end{enumerate}
For each case, a pool of $10N$ circuits per depth is simulated with stim~\cite{Gidney2021Stim}, and the
pool means are used as the truth. 
Each experiment resamples $N$ circuits per depth from the pool and is analysed as the hardware runs ($200$ experiments per case, $50$ at $w=51$; Table~\ref{tab:simhw}).

\begin{table*}[t]
\caption{Simulations matched to the hardware designs ($\delta=0.025$; $200$ experiments per case, $50$ at $w=51$). 
Coverage is the percentage of experiments in which every per-depth interval of Proposition~\ref{prop:mean} contains the true mean, so
that every window interval of Proposition~\ref{prop:window} contains the true average decay. 
Power is the rejection rate of the averaged e-ratio test. 
Gaussian is the percentage of experiments in which the
Gaussian $95\%$ interval for the EPLG contains the true average EPLG over all depths. 
$^\dagger$ flag results that 
change when the truth is moved within three standard deviations of its sampling error (see text).}
\label{tab:simhw}
\begin{ruledtabular}
\footnotesize
\begin{tabular}{lccccccccccc}
 & Cover & \multicolumn{5}{c}{Test rejects (\%)} & \multicolumn{5}{c}{Gaussian covers (\%)}\\
Setup & (\%) & Mark. & MEM & HEAT & LEAK & TRANS & Mark. & MEM & HEAT & LEAK & TRANS\\\hline
Rigetti-like, $w=3$ & $100.0$ & $0$ & $100$ & $100$ & $64.5$ & $100$ & $94^\dagger$ & $0$ & $0$ & $0^\dagger$ & $0$\\
IBM-like, $w=3$ & $99.5$ & $0$ & $100$ & $100$ & $100$ & $100$ & $94.5^\dagger$ & $0^\dagger$ & $0$ & $0$ & $6.5^\dagger$\\
Rigetti-like, $w=7$ & $99.5$ & $0$ & $100$ & $100$ & $100$ & $100$ & $95.5^\dagger$ & $0.5^\dagger$ & $0$ & $0$ & $0$\\
IBM-like, $w=7$ & $100.0$ & $0$ & $100$ & $100$ & $100$ & $100$ & $93.5^\dagger$ & $12.5^\dagger$ & $0$ & $0$ & $91^\dagger$\\
IBM-like, $w=51$ & $100.0$ & $0$ & $100$ & $100$ & $22$ & $100$ & $96^\dagger$ & $6^\dagger$ & $0$ & $0$ & $0$\\
\end{tabular}
\end{ruledtabular}
\end{table*}

\emph{Validity and power.} 
The guarantees hold in every case with coverage at least $99.5\%$ against the promised $97.5\%$.
The test never rejects under Markovian noise, and the certified violation bound $\cw\eta_{\mathrm{lo}}$ never exceeds the true one in any of the $4250$ experiments. 
The test detects memory, heating and the transient in every experiment, and leakage in every setup except two, at $w=3$ with Rigetti-like rates and at $w=51$ ($64.5\%$ and $22\%$, against $99.5\%$ and $92\%$ for $\chi^2$), where $F$ has decayed to near zero at the deepest depths. 
The Gaussian intervals miss the true average EPLG in every experiment in $13$ of the $20$ cases with a violation.

\emph{Precision of the truth.} The truth itself carries sampling noise from the finite pool: its standard deviation is $0.2$--$0.4\%$ of the rate in most cases, and up to $22\%$ under leakage at $w=3$ with Rigetti-like rates. 
We count a coverage result as validated only if it is unchanged for every truth within three standard deviations. 
The certified intervals are at least $12$ standard deviations wide (half-width), and their coverage stays at or above $99\%$ for every such truth in all cases but the one above, where the truth is undetermined. 
The Gaussian intervals are $0.5$--$6$ standard deviations wide. 
Their coverage could not be validated except where it fails outright: it is $0\%$ for every such truth in $13$ of the $20$ violation cases. Daggers in Table~\ref{tab:simhw} mark the remaining results. 
The certified all-depth intervals are $3$--$5.4$ times wider than the Gaussian ones under Markovian noise, and $2.5$--$5.4$ times with a violation, except where $F$ has decayed to near zero at the deepest depth; this is the price of assumption-free guarantees.

\subsection{Drift}
\label{sec:res-drift}

Under hardware drift, running the circuits in depth order may invalidate the test because the observed rate will change across depths instead of staying constant.
Interleaving the depths makes the certified intervals robust to drift.
In simulated runs of the hardware designs with Markovian noise whose error rates rise linearly by $50\%$ over the run, the interleaved intervals contained the run-averaged truth in every run ($25$ at $w=3$, $25$ at $w=7$, $8$ at $w=51$) and the test never rejected. 
When the depths run one after another, the intervals always miss the truth and the test rejects in $100\%$, $92\%$ and $100\%$ of runs.
The selected-depth intervals then cover the mean over their part of the run, with drift appearing as unexpected dependence of the decay rate on depth. Fixing the bets in advance helps robustness. 
For one depth with $3000$ circuits whose rescaled mean rises linearly from $0.5$ to $0.7$ (standard deviation $0.05$), letting the bets depend on a running variance computed in run order \cite{WaudbySmithRamdas2024} missed the run average in $35\%$ of $2000$ runs at $\delta=0.025$.
With fixed bets as in \eqref{eq:bets}, the interval never missed it.

On hardware, running batches of interleaved depths guarantees that all depths have the same time profile (equal median result times). 
Four consecutive time blocks of each run agree within their certified widths at every depth. 
Slower drift within the runs does not disappear. 
The polarization is correlated with time at most depths on Cepheus at $w=3$ and Kingston at $w=51$ (Spearman $p<10^{-3}$), and on Kingston at $w=51$, $F(16)$ falls from $0.064$ in the first block to $0.047$ in the last. 
But the run-averaged means used in  Proposition~\ref{prop:mean} account for this. 
Within-block drifts can also modify the decay between early and later times \cite{Fogarty2015} and cannot be excluded as a cause of the observed transients.

\subsection{Circuits versus shots}
\label{sec:res-budget}

\begin{figure*}[t]
\includegraphics[width=0.8\textwidth]{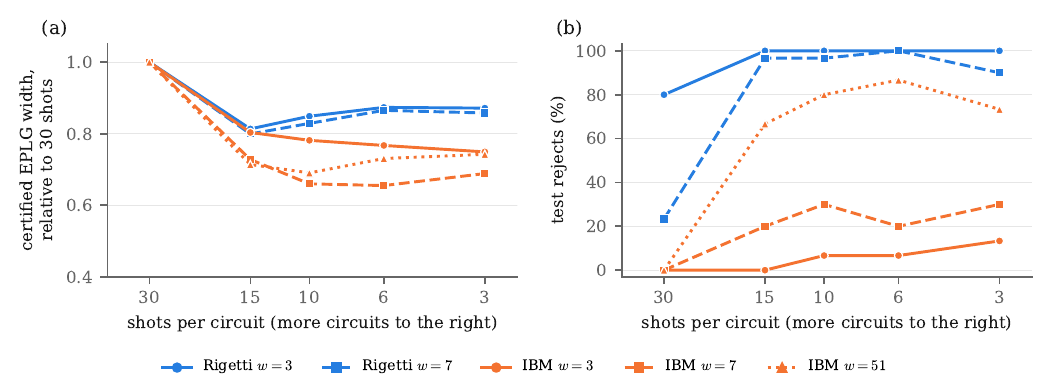}
\caption{Splits of $9000$ shots per depth emulated on the hardware data by subsampling circuits and shots ($30$ subsamples each, all depths, $\delta=0.025$,  for a minimum of $3$ shots). 
(a) Median width of the certified all-depth EPLG interval, relative to $30$ shots per circuit.
(b) Rejection rate of the averaged e-ratio test.}
\label{fig:budget}
\end{figure*}

For $N$ circuits per depth with $n_s$ shots each, the law of total variance gives
\begin{equation}
  \mathrm{Var}(\bar S)=\frac{\sigma_c^2}{N}+\frac{\bar v}{Nn_s},
  \label{eq:var}
\end{equation}
where $\sigma_c^2$ is the variance of the expected polarization across circuits and $\bar v$ the mean single-shot variance~\cite{WallmanFlammia2014, Dirkse2019Unitarity, Kwiatkowski2023}. 
At a fixed number of shots $T=Nn_s$, only the first term depends on the split, and it decreases with $N$. We emulated other splits by subsampling each main run without replacement, $N$ of its circuits per depth and $n_s$ of each circuit's $30$ shots, $30$ times per split, each analysed as the main runs
(Fig.~\ref{fig:budget}). 
At $9000$ shots per depth, going from $300\times30$ to $3000\times3$ narrows the certified all-depth EPLG interval by $13$--$31\%$ and raises the power of the test from $0$--$80\%$ to $13$--$100\%$. 

% =====================================================================
\section{Discussion}
\label{sec:discussion}
% =====================================================================

\emph{Non-exponential decay.} 
On every chain we measured, the exponential model fails at short depths, by an amount that our test certifies, and nothing in a Gaussian or bootstrap analysis signals it beyond a $\chi^2$ value. 
MRB theory predicts an exponential decay for Markovian noise, up to gate-dependent corrections that decay quickly with depth \cite{Wallman2018GateDependent, Proctor2017WhatRB}. Our simulations of the same circuits show that those corrections are negligible here. 
The departure is therefore not explained by gate-dependent corrections, and is likely of the kind seen with slow noise \cite{Fogarty2015} and expected for non-Markovian errors \cite{FigueroaRomero2021, Brillant2025}. Identifying its cause is beyond the scope of this work. 
There is then no single decay rate to report, but the certified average decays of Proposition \ref{prop:window} stay valid and show how the
error per layer changes with depth. 
We suggest reporting them with, or instead of, a fitted rate: they hold for all depths at once, they reduce to the decay rate when the model holds, and they hold for any device.
The price paid is in the number of circuits needed to obtain informative intervals. 
The interval widths depend directly on a hyperparameter of the testing-by-betting algorithm: the cap on the bets, $c/(1-\smin)$.
The cap guarantees the capital stays positive even if a circuit lands at $\smin$. 
When the circuit polarizations vary by only a few percent, the (optimal) bets the variance alone would choose are larger than this cap \cite{WaudbySmithRamdas2024}.
In other words, the capital grows more slowly than with growth-optimal bets. 
On the other hand, raising the cap implicitly assumes circuits near $\smin$ do not occur, a kind of distributional assumption this work aims to avoid. 
A smaller loss comes from fixing the bet scale. 
This causes the algorithm to \emph{overbet} weak instances, but does not affect validity. 
Improvements that keep the guarantee can come from multiplying e-values instead of averaging them, selecting advantageous depth pairs in advance, or tuning the bets to each pair from a pilot run~\cite{WaudbySmithRamdas2024}.

\section*{Data and code availability}
The simulated datasets behind every synthetic figure and table, the per-experiment analysis outputs and the code are available at~\cite{MRBZenodo}. 
Each pool stores, for every depth, the Hamming distance between each shot's outcomes, the ideal output of its circuit, the noise parameters, the random seeds, and the software versions.
The drift runs also store execution indexes for every circuit. 
The hardware data use the same format, with in addition the raw bit strings, each circuit's submission index and the time its result was written, the task identifiers, calibration snapshots taken before and after each run, the programs as executed (OpenQASM, as stored by Amazon Braket), and additional health checks, monitoring logs, the analysis plans with their dated notes, the
identifiers of cancelled tasks, and data of void runs (faulty devices).

\appendix
\section{Finite-sample validity}
\label{app:design}

\subsection{Rare circuits}
\label{sec:design}

The distribution-free guarantee does not come for free. 
Suppose that $1\%$ of the circuits were catastrophic, with $S_C$ near $\smin$. 
With $30$ circuits per depth, $74\%$ of experiments contain none of them, and nothing in those data can reveal them. 
A method designed to be valid for every device must allow for such circuits. 
The following proposition makes this precise.

\begin{proposition}[Rare circuits are invisible]
\label{prop:contam}
Let $P$ be any data distribution from independent circuits. 
Let $Q$ be an adversarial distribution that, at each depth $d$, replaces an $\varepsilon_d$-fraction of the circuits with catastrophic circuits with $S_C=\smin$ (or $S_C=1$). 
Then for every event $A$ computed from $N$ circuits per depth,
\begin{equation}
  \Prob_Q(A)\ \ge\ \prod_{d}(1-\varepsilon_d)^{N}\,\Prob_P(A).
  \label{eq:contam}
\end{equation}
\end{proposition}
\begin{proof}
With probability $\prod_d(1-\varepsilon_d)^N$, no replaced circuit is drawn, and then the data have law $P$.
\end{proof}

This is the quantitative, bounded-support version of the contamination argument of \cite{BahadurSavage1956} showing that no non-trivial confidence interval for a mean exists over all distributions on the real line. 
A first consequence limits every lower confidence bound.
\begin{proposition}[Floor for distribution-free lower bounds]
\label{prop:floor}
Let $L$ be any function of $N$ i.i.d.\ observations such that $\Prob_Q(L>\mu_Q)\le\delta'<\tfrac12$ for every distribution $Q$ on $[\smin,1]$, where $\mu_Q$ is the mean of $Q$. 
Then, for every distribution $P$ on $[\smin,1]$ with mean $\mu_P$,
\begin{equation}
  \begin{gathered}
  \Prob_P\bigl(L\le\mu_P-\varepsilon\,(\mu_P-\smin)\bigr)\ \ge\ \tfrac12,\\
  \varepsilon=1-(2\delta')^{1/N}\approx\frac{\log\bigl(1/(2\delta')\bigr)}{N}.
  \end{gathered}
  \label{eq:floor}
\end{equation}
\end{proposition}

\begin{proof}
Apply Proposition~\ref{prop:contam} at one depth, with an atom at $\smin$ in proportion $\varepsilon$, so that $\mu_Q=\mu_P-\varepsilon(\mu_P-\smin)$, and $A=\{L>\mu_Q\}$. 
Then
$\Prob_P(A)\le\delta'/(1-\varepsilon)^N=\tfrac12$.
\end{proof}

The proposition implies that in at least half of all experiments, any valid lower bound lies at least $\varepsilon(F(d)-\smin)$ below the mean. 
This holds for any data and, in particular, for data with no spread. 
Therefore, the lower bound depends on the number of circuits $N$, and not on the number of shots $n_s$.
Each circuit contributes one observation $S_C\in[\smin,1]$, however many shots it receives. For the typical MRB allocation of $N\approx50$
circuits per depth, with $\delta'=0.01$, the floor is about $0.1$ in polarization.

To test empirically that Proposition~\ref{prop:mean} holds for every $N$ and every distribution, we simulated a population in which a fraction $\varepsilon$ of the circuits fail. 
A pool of $30\,000$ circuits per depth was simulated with the Markovian noise of the Rigetti-like $w=3$ setup of Section \ref{sec:res-sim} (same depths, $30$ shots), and a fraction $\varepsilon$ of them was replaced by failed circuits whose output is uniformly random, so that $S_C\approx0$. 
Each experiment resamples $N$ circuits per depth from the pool with replacement, so the pool means are the exact truth for every method. 
We compare the joint coverage, over all eight depths and for $\delta=0.025$, of the per-depth intervals of Proposition~\ref{prop:mean} with that of Gaussian intervals (mean $\pm$ a Student-$t$ quantile times the standard error, with a Bonferroni correction over depths).

\begin{table}[h]
\caption{Joint coverage (\%) of the per-depth intervals over all eight depths ($\delta=0.025$, promised $97.5\%$) when a fraction $\varepsilon$ of the circuits fail. 
Cert. is the coverage in Proposition~\ref{prop:mean}. 
Gauss. are the Gaussian intervals with a
Bonferroni correction. 
We run $1000$ experiments per entry for $N\le100$, $500$ at $N=300$, $300$ at $N=1000$, $200$ at $N=3000$.}
\label{tab:rare}
\begin{ruledtabular}
\begin{tabular}{rcccccc}
 & \multicolumn{2}{c}{$\varepsilon=0$} & \multicolumn{2}{c}{$\varepsilon=1\%$} & \multicolumn{2}{c}{$\varepsilon=3\%$}\\
$N$ & Cert. & Gauss. & Cert. & Gauss. & Cert. & Gauss.\\\hline
$10$ & $100$ & $97.4$ & $100$ & $94.6$ & $100$ & $87.1$\\
$30$ & $100$ & $97.8$ & $100$ & $93.4$ & $99.8$ & $75.9$\\
$100$ & $99.9$ & $97.2$ & $100$ & $91.3$ & $99.9$ & $84.3$\\
$300$ & $100$ & $97.6$ & $100$ & $94.2$ & $100$ & $95.0$\\
$1000$ & $99.7$ & $98.7$ & $100$ & $96.7$ & $100$ & $97.7$\\
$3000$ & $100$ & $97.0$ & $100$ & $98.0$ & $100$ & $97.5$\\
\end{tabular}
\end{ruledtabular}
\end{table}
Without failed circuits, the Gaussian intervals stay close to their target level at every $N$ ($97.0$--$98.7\%$, Table~\ref{tab:rare}). 
With failed circuits and $N\le100$, coverage falls to $91$--$95\%$ with $\varepsilon=1\%$ and $76$--$87\%$ with $\varepsilon=3\%$. 
At $N=30$, most samples contain few or no failed circuits, so the spread does not reveal them. 
As expected, coverage is re-established when $N\varepsilon$ is large enough for every sample to contain several, here at $N\approx300$. 
The certified intervals contain the truth in at least $99.7\%$ of the experiments, for every $N$ and $\varepsilon$ (they miss it in $5$ of $12000$).
This exceeds the promised $97.5\%$, reflecting the conservatism required by the assumption-free setup discussed above.

\section{Consistency of the test}
\label{app:consistency}

\begin{proof}[Proof of Proposition~\ref{prop:consistency}]
Fix a pair $(d,d')$ with its matched circuits. By (A1), the means of $S_{d',i}$ and $S_{d,i}$ given the outcomes of all
circuits run before them are $F_i(d')$ and $F_i(d)$, and their averages over $i$ are $\bar F(d')$ and $\bar F(d)$.
Ordered by run time, the centred outcomes $S_{d',i}-F_i(d')$ and $S_{d,i}-F_i(d)$ are martingale differences bounded by
$1-\smin$, so by the Azuma--Hoeffding inequality their averages over $i$ are $O_P(N^{-1/2})$. Since $Z_i(r)$ is affine
in $r$, this gives, uniformly in $r\in[0,1]$,
\begin{equation*}
  \frac1N\sum_iZ_i(r)=\bar F(d')-r\bar F(d)+O_P(N^{-1/2}).
\end{equation*}
Each bet of the grid is $\lambda_k=a_k/\sqrt N$, with $a_k=\sqrt{2L_0}/\sigma_k$, $L_0=\log(2|\mathcal{P}|/\delta_0)$ and
$\sigma_k$ scaled by $1-\smin$ as in Sec.~\ref{sec:test}, so for large $N$ the cap is inactive and $|\lambda_kZ_i|\le c$.
Using $\log(1+x)\ge x-\kappa_cx^2$ for $x\ge-c$, with $\kappa_c=(-c-\log(1-c))/c^2$, and $|Z_i|\le1-\smin$, the
log-capital of term $k$ with sign $s=\pm1$ satisfies, uniformly in $r$,
\begin{equation*}
  \sum_i\log\bigl(1+s\lambda_kZ_i(r)\bigr)\ \ge\ a_k\sqrt N\,s\bigl[\bar F(d')-r\bar F(d)\bigr]-O_P(1).
\end{equation*}
For each $p$, choose by Eq.~\eqref{eq:sep} a pair and a sign for which $s[\bar F(d')-p^{\,d'-d}\bar F(d)]\ge m$.
Since $E(p)$ is at least $1/(2K|\mathcal{P}|)$ times any one of its terms, and there are finitely many pairs, signs and
bets,
\begin{equation*}
  \log\min_{p\in[0,1]}E(p)\ \ge\ a_0\sqrt N\,m-O_P(1)-\log(2K|\mathcal{P}|)\ \to\ \infty
\end{equation*}
in probability, so $\Prob(\hat p\le\delta)=\Prob(\min_pE(p)\ge1/\delta)\to1$. The same bound holds for every term at
both endpoints of every grid cell, so the computed bound $\min_j\underline{E}_j$ of Eq.~\eqref{eq:gridbound} also
diverges, at any grid resolution.
\end{proof}

The proof also gives the rate. For a stable device and large $N$, a pair whose mean difference is $z$ standard errors
from zero, $z=\sqrt N|F(d')-rF(d)|/\sigma$, reaches, with the grid term whose $\sigma_k$ is closest to
$\sigma=\mathrm{sd}(S_{d'}-rS_d)$ (within a factor $2^{1/4}$), a log-capital of about $\sqrt{2L_0}\,z-L_0-\log K$, and
the averaged e-ratio crosses $1/\delta$ when this exceeds $\log(2|\mathcal{P}|/\delta)$. With $\delta_0=\delta$ this
means $z\gtrsim\sqrt{2\log(2|\mathcal{P}|/\delta)}$, which is $3.5$ for $|\mathcal{P}|=10$ and $\delta=0.05$, against
$2.0$ for a Gaussian test of the same pair: about three times more circuits for the same evidence. This is the testing
counterpart of the width of betting intervals with the same tuning of the bets, which converges to the oracle
Bernstein width, $\sigma\sqrt{2\log(2/\alpha)/N}$, rather than to the Gaussian width~\cite{WaudbySmithRamdas2024}.

\bibliography{myrefs}

\end{document}